# Hopf Criticality from the Static Current–Voltage Curve in a Memristive Oscillator Model

**Rubén Blesa**[a]**, Juan R. Torregrosa**[a]**, Alicia Cordero**[a]**, Juan Bisquert**[b]**, Roberto Fenollosa***[b]

[a]Instituto Universitario de Matemática Multidisciplinar, Universitat Politècnica de València, Camino de Vera s/n, 46022 València, Spain
[b]Instituto de Tecnología Química (ITQ), Consejo Superior de Investigaciones Científicas–Universitat Politècnica de València, 46022 València, Spain

*Corresponding author. E-mail address: rfenollo@itq.upv.es

## Abstract

Memristive self-oscillators built on S-type negative differential resistance are basic units of oscillator-based and probabilistic hardware. For a two-variable oscillator with current relaxation, we show that the local static current–voltage curve and the series resistance determine the sign of the first Lyapunov coefficient at Hopf onset. We derive the coefficient in closed form for an arbitrary quasi-static I–V characteristic. Along the Hopf locus it is the negative of a positive factor times a polynomial in four resistances: the static resistance, the differential resistance and two curvature resistances built from the second and third voltage derivatives. At a specified operating point the capacitance and internal response time determine the threshold and time scales, but not its local criticality. A locally linear NDR branch is subcritical, whereas the large-load limit is governed by a local function of the I–V curve. Application to a measured $NbO_x$ characteristic yields alternating criticality intervals, with smooth zeros distinguished from sign changes at cubic-spline joins. Reference periodic solutions illustrate the two local types and selected coexistence examples. The same coefficient provides the leading-order physical voltage excursion near onset. The result gives a model-based reading of oscillation criticality from the static characteristic.

## 1. Introduction

Volatile memristors with S-type negative differential resistance (NDR), such as those based on $NbO_x$, $VO_2$ and $SiO_x$, produce self-sustained electrical oscillations when connected in series with a resistor and in parallel with a capacitor [1–5]. These relaxation oscillators behave as artificial neurons [2,6] and are the building blocks of oscillatory and probabilistic computing schemes [6–8]. In probabilistic bits (p-bits), the stochastic suppression of oscillations produces a random output whose probability is controlled by the applied voltage [4,5,8,9].

The onset of oscillation in these circuits is a Hopf bifurcation: as a circuit parameter crosses a critical value, a stationary state loses stability and a limit cycle is born [10–12]. The bifurcation can occur in two forms. In a supercritical Hopf bifurcation a stable cycle of small amplitude grows continuously from the equilibrium. In a subcritical one a small unstable cycle surrounds the stable equilibrium before the threshold and shrinks onto it at the threshold; beyond it the system leaves the rest state abruptly. When a stable oscillation of large amplitude also exists, the subcritical case gives a range of parameters where rest and oscillation coexist, which can support hysteresis [10–12]. Whether a Hopf bifurcation is supercritical or subcritical (its criticality) is given by the sign of the first Lyapunov coefficient $\ell_1$: supercritical for $\ell_1 < 0$ and subcritical for $\ell_1 > 0$ [11,12].

Criticality has direct consequences for applications. A supercritical onset gives an oscillator whose amplitude and frequency are tuned continuously, as required in coupled-oscillator networks. A subcritical onset, combined with a coexisting large oscillation, gives bistability, which enhances the response of a device to fluctuations near threshold. In a recent work on Nb-based memristive oscillators [13] it was shown that the boundary between rest and oscillation contains both supercritical and subcritical segments, and that in subcritical regions rest and oscillation coexist and organize the stochastic spiking used in p-bits. The device was described by a minimal two-dimensional model built from the measured quasi-static I–V characteristic [13,14], and the criticality was established by integrating the dynamics at many points of the Hopf boundary.

In this paper we obtain the criticality analytically for this class of models. We compute the first Lyapunov coefficient of the memristive oscillator model for an arbitrary I–V curve and show that, at a given operating point, its sign depends only on four resistances defined by the I–V curve and on the series resistance. The result provides general rules — a linear NDR branch is always subcritical, supercriticality requires curvature of the I–V curve — and a map of criticality along the Hopf locus of a device. It also gives the amplitude of the small cycles near onset. In Section 2 we present the model and the Hopf conditions. Section 3 derives the first Lyapunov coefficient. Section 4 expresses it in terms of the I–V curve and states its general consequences. Section 5 applies the criterion to the measured device of Ref. [13] and compares it with direct simulations, and Section 6 discusses the results.

## 2. Model and Hopf conditions

We introduce the oscillator model, the equilibrium and the conditions for a Hopf bifurcation, which we write in terms of the resistances of the I–V curve.

The circuit consists of a memristor in parallel with a capacitance $C$, connected through a series resistance $R$ to a constant voltage $V_a$ [13,14]. Let $u$ be the voltage across the device and $x$ a current-like internal variable that sets the conductance $g(x)$ of the memristor, so that the device current is $I = g(x)u$. The model is

$$\frac{du}{dt} = \frac{1}{C}\left[\frac{V_a}{R} - \left(\frac{1}{R} + g(x)\right)u\right], \qquad \tau_k \frac{dx}{dt} = u\,g(x) - x \tag{1}$$

The first equation is current conservation; the second describes the delayed relaxation of the internal variable towards the device current with response time $\tau_k$, which is the chemical-inductor type of memory that produces inductive and neuron-like behaviour in many devices [14–16]. Equation (1) defines the class of models studied in this work: a two-variable oscillator in which the internal state relaxes linearly towards the instantaneous current, and in which the same product $u\,g(x)$ enters the two balances. At equilibrium $x = g(x)u = I$, so the conductance is obtained from the measured quasi-static characteristic $V(I)$ as

$$g(x) = \frac{x}{V(x)} \tag{2}$$

This representation makes the measured I–V curve the only device-specific input of the model. The equilibrium $(u^*, x^*)$ satisfies

$$u^* = V(x^*), \qquad V(x^*) + R\,x^* = V_a \tag{3}$$

and therefore lies at the intersection of the I–V curve with the load line. It depends on $V_a$ and $R$ but not on $C$ or $\tau_k$. Writing $g_j = g^{(j)}(x^*)$ for $j = 0,1,2,3$, the Jacobian matrix at the equilibrium is

$$J = \begin{pmatrix} -\frac{1/R+g_0}{C} & -\frac{u^* g_1}{C} \\ \frac{g_0}{\tau_k} & \frac{u^* g_1 - 1}{\tau_k} \end{pmatrix} \tag{4}$$

The spectral Hopf conditions are a zero trace and a positive determinant. From Eq. (4) we obtain:

$$\operatorname{tr} J = -\frac{1/R+g_0}{C} + \frac{u^* g_1 - 1}{\tau_k}$$

$$\det J = \frac{1 - u^* g_1 + R g_0}{R C \tau_k}$$

At a positive operating point, let $\rho = V/I$ be the static resistance and let $r_d = dV/dI$ be the differential resistance, both evaluated at the equilibrium current. Differentiating $g = I/V$ before evaluating the equilibrium gives $g_0 = 1/\rho$ and $u^* g_1 = 1 - r_d/\rho$. Setting the trace to zero and substituting the resulting capacitance into the determinant yields

$$C_H = \frac{\tau_k\,(R+\rho)}{R\,|r_d|}, \qquad \omega_0^2 = \frac{(R+r_d)\,|r_d|}{\rho\,(R+\rho)\,\tau_k^2} \tag{5}$$

Here the physical conditions are $R > 0$, $\rho > 0$ and $\tau_k > 0$. On the NDR branch, $r_d < 0$ and $R > |r_d|$ ensure that both the critical capacitance and the squared frequency in Eq. (5) are positive. These expressions are equivalent to the conductance forms obtained directly from the Jacobian. A nondegenerate local Hopf classification additionally requires a sufficiently smooth neighbourhood and a nonzero first Lyapunov coefficient. The equilibrium is stable for $C < C_H$ and unstable for $C > C_H$. The crossing is transverse because

$$\sigma_C = \left.\frac{\partial \mathrm{Re}\,\lambda}{\partial C}\right|_{C=C_H} = \frac{R+\rho}{2R\rho {C_H}^2} > 0$$

## 3. First Lyapunov coefficient

The planar formula of Guckenheimer and Holmes [11] provides an explicit expression for the first Lyapunov coefficient in terms of second- and third-order derivatives of the nonlinear vector field. Its direct application requires a specific representation: the critical equilibrium must lie at the origin, and the linear part must be written as a rotation. In the notation adopted here, the required form is

$$\begin{matrix} \dot{\xi} = -\omega_0 \eta + \Phi(\xi, \eta) \\ \dot{\eta} = \omega_0 \xi + \Psi(\xi, \eta) \end{matrix}, \quad \omega_0 > 0.$$

The terms involving the Hopf frequency describe the linearized motion at the critical point, whereas $\Phi$ and $\Psi$ contain the nonlinear contributions. Because the equilibrium value and the complete linear part have already been separated, these functions satisfy

$$\Phi(0,0) = \Psi(0,0) = 0, \quad \nabla\Phi(0,0) = \nabla\Psi(0,0) = 0.$$

Their Taylor expansions therefore begin at total degree two, and their second- and third-order derivatives are the quantities entering the coefficient formula in Eq. (9).

The original circuit equations are not generally expressed in this form. Two distinct changes of coordinates are therefore required. First, the translation $\delta u = u - u^*, \quad \delta x = x - x^*$ places the critical equilibrium at the origin and allows the linearized dynamics to be separated from the nonlinear remainder. Second, an invertible real linear transformation maps the critical Jacobian to the rotational matrix shown above. The translation alone does not produce this matrix: the existence of purely imaginary eigenvalues determines the linear dynamics up to a change of basis, but does not imply that the original coordinate axes already provide the required basis.

These transformations do not modify the physical model or its local dynamics; they express the same system in coordinates suited to the calculation. However, the nonlinear vector must be transformed consistently with the linear part. If the coordinate change is written as

$$\begin{pmatrix} \delta u \\ \delta x \end{pmatrix} = T \begin{pmatrix} \xi \\ \eta \end{pmatrix},$$

then the nonlinear components must first be evaluated at the transformed arguments and subsequently multiplied by the inverse of $T$. Physical time is retained throughout. The following subsections carry out these steps explicitly, specify the coordinate scale, and evaluate the planar coefficient with the resulting transformed derivatives. The calculation is performed at the critical parameter values and requires a sufficiently smooth neighbourhood of the equilibrium; for the cubic representation, this requirement is understood locally within a smooth spline piece.

### 3.1 Translation and separation of the nonlinear remainder

Write $u = u^* + \delta u$ and $x = x^* + \delta x$. In the product $ug(x)$, the equilibrium contribution is $u^* g_0$ and the linear contributions are $g_0 \delta u$ and $u^* g_1 \delta x$. Subtracting these terms leaves a shared nonlinear remainder:

$$\mathcal{R}(\delta u, \delta x) = u^*[g(x^* + \delta x) - g_0 - g_1 \delta x] + \delta u[g(x^* + \delta x) - g_0] \tag{6}$$

The equilibrium and first derivatives of this remainder vanish at the origin. Consequently, it begins at quadratic order. The translated vector field is the critical linear part plus the two weighted components

$$\mathcal{R}_u = -\frac{\mathcal{R}}{C_H}$$

$$\mathcal{R}_x = \frac{\mathcal{R}}{\tau_k}$$

The opposite signs and the two time-scale factors are inherited from the current balance and the internal relaxation equation. They must be retained when transforming the nonlinear terms; substituting new arguments alone does not perform that transformation.

### 3.2 Real eigenbasis and rotational coordinates

For clarity, denote the three independent entries of the zero-trace critical Jacobian by

$$j_{11} = -\frac{1/R + g_0}{C_H}, \quad j_{12} = -\frac{u^* g_1}{C_H}, \quad j_{21} = \frac{g_0}{\tau_k} \tag{7}$$

$$J_H = \begin{pmatrix} j_{11} & j_{12} \\ j_{21} & -j_{11} \end{pmatrix}, \quad {j_{11}}^2 + j_{12} j_{21} = -{\omega_0}^2$$

Since the squared frequency is positive, $j_{12} j_{21} < 0$ and, in particular, $j_{12}$ is nonzero. An eigenvector associated with the positive imaginary eigenvalue has components $(j_{12}, -j_{11} + i\omega_0)$. Taking its real part and the negative of its imaginary part gives the invertible real change of basis

$$T = \begin{pmatrix} j_{12} & 0 \\ -j_{11} & -\omega_0 \end{pmatrix}$$

$$T^{-1} = \frac{1}{-j_{12}\omega_0} \begin{pmatrix} -\omega_0 & 0 \\ j_{11} & j_{12} \end{pmatrix}$$

$$\begin{pmatrix} \delta u \\ \delta x \end{pmatrix} = T \begin{pmatrix} \xi \\ \eta \end{pmatrix}, \quad T^{-1} J_H T = \begin{pmatrix} 0 & -\omega_0 \\ \omega_0 & 0 \end{pmatrix}$$

### 3.3 Transformation of the nonlinear components

Let $\hat{\mathcal{R}}$ denote the shared remainder after substituting the new coordinates. The nonlinear vector in the new equations is obtained by applying the inverse basis matrix to the two original nonlinear components:

$$\hat{\mathcal{R}}(\xi,\eta) = \mathcal{R}(j_{12}\xi, -j_{11}\xi - \omega_0\eta)$$

$$\begin{pmatrix} \Phi \\ \Psi \end{pmatrix} = T^{-1} \begin{pmatrix} -\frac{\hat{\mathcal{R}}}{C_H} \\ \frac{\hat{\mathcal{R}}}{\tau_k} \end{pmatrix}$$

The first row gives $\Phi$ immediately. For the second row, the zero-trace relation implies the following identity, which fixes the sign and the scale of the second transformed component:

$$\frac{j_{11}}{C_H} - \frac{j_{12}}{\tau_k} = \frac{1}{C_H\tau_k}$$

$$\Phi = -\frac{\hat{\mathcal{R}}}{j_{12}C_H}, \quad \Psi = -\frac{\Phi}{\tau_k\omega_0} \tag{8}$$

The proportionality in Eq. (8) is a property of this particular model at the critical capacitance, not an assumption for an arbitrary planar system. Both transformed components start at second order. Their quadratic and cubic derivatives are obtained by expanding the same shared remainder, as detailed in Eqs. (A.1)–(A.3) of Appendix A.

### 3.4 Planar formula and closed conductance form

For a system with this linear rotation, the Guckenheimer–Holmes convention [11] gives

$$\ell_1 = \frac{1}{16}\left(\mathcal{D}_3 + \frac{\mathcal{D}_{22}}{\omega_0}\right) \tag{9}$$

Here the contractions collect the third derivatives and the products of second derivatives, respectively; every derivative is evaluated at the origin of the new coordinates:

$$\mathcal{D}_3 = \Phi_{\xi\xi\xi} + \Phi_{\xi\eta\eta} + \Psi_{\xi\xi\eta} + \Psi_{\eta\eta\eta}$$

$$\mathcal{D}_{22} = \Phi_{\xi\eta}\left(\Phi_{\xi\xi} + \Phi_{\eta\eta}\right) - \Psi_{\xi\eta}\left(\Psi_{\xi\xi} + \Psi_{\eta\eta}\right) - \Phi_{\xi\xi}\Psi_{\xi\xi} + \Phi_{\eta\eta}\Psi_{\eta\eta}$$

The mixed cubic derivatives carry a factorial factor of two, whereas pure cubic derivatives carry a factor of six. These factors and the minus sign in Eq. (8) are essential for the cancellations. Substitution of the expressions of Appendix A into Eq. (9), followed by use of the critical relations, yields the conductance form in Eq. (A.4). No change of the physical model or additional dynamical approximation is introduced in this algebraic reduction.

For comparison with the convention of Kuznetsov [12], we specify the eigenvector scale in the rotational coordinates: $q_{\mathrm{rot}} = (1, -i)$ and $p_{\mathrm{rot}} = (1/2, -i/2)$, with the Hermitian pairing $\langle p_{\mathrm{rot}}, q_{\mathrm{rot}} \rangle = 1$. With this choice, the coefficient in Eq. (9) equals $\omega_0/4$ times that convention. The factor is positive and does not change criticality. A different eigenvector normalization changes the numerical coefficient, so magnitudes should only be compared together with the coordinate scale.

## 4. Application of the planar calculation to the memristive model

Section 3 established the coordinate representation required by the planar formula. We now apply that construction to the memristive equations, keeping the critical parameters fixed while taking state derivatives. The calculation proceeds from the nonlinear terms of the original equations to the transformed derivatives and then to the particular Lyapunov coefficient. Only after obtaining that coefficient do we express its sign in terms of the static current–voltage characteristic.

Throughout this section, all conductance derivatives are evaluated at the same equilibrium. The calculation requires a neighbourhood in which $V(x)$ is nonzero and the derivatives up to third order exist. For a cubic spline, this means working inside a smooth piece rather than assigning a two-sided third derivative at a join.

### 4.1 Origin of the nonlinear remainder

The only nonlinear product in the model is $ug(x)$, which enters the voltage and internal-state equations with different signs and time-scale factors. After translating the equilibrium, its constant contribution and its linear terms belong to the equilibrium balance and the Jacobian, respectively. What remains is the common nonlinear function defined in Eq. (6). The two components of the nonlinear vector are therefore

$$\mathcal{R}_u = -\frac{\mathcal{R}}{C_H}$$

$$\mathcal{R}_x = \frac{\mathcal{R}}{\tau_k}$$

This shared structure is useful because it avoids two independent Taylor expansions. Since the original equations are affine in $u$, every second- or third-order derivative involving at least two differentiations with respect to $u$ vanishes. The nonzero derivatives required for the calculation are

$$(\mathcal{R}_u)_{ux} = -\frac{g_1}{C_H}, \quad (\mathcal{R}_x)_{ux} = \frac{g_1}{\tau_k}$$

$$(\mathcal{R}_u)_{xx} = -\frac{u^* g_2}{C_H}, \quad (\mathcal{R}_x)_{xx} = \frac{u^* g_2}{\tau_k}$$

$$(\mathcal{R}_u)_{uxx} = -\frac{g_2}{C_H}, \quad (\mathcal{R}_x)_{uxx} = \frac{g_2}{\tau_k}$$

$$(\mathcal{R}_u)_{xxx} = -\frac{u^* g_3}{C_H}, \quad (\mathcal{R}_x)_{xxx} = \frac{u^* g_3}{\tau_k}$$

In the displayed derivatives, the subscript on the remainder labels the equation component, whereas the subscript outside parentheses denotes differentiation with respect to the translated variables $\delta u$ and $\delta x$ at the origin. The constant and first-order contributions have already been removed; none of them should be included again when applying the coefficient formula.

## 4.2 Shared remainder in the rotational coordinates

The Taylor polynomial of the common remainder through total degree three is obtained by multiplying the conductance expansion by the translated voltage. Denoting this truncation by a bracketed superscript [3] we obtain:

$$\mathcal{R}^{[3]} = \frac{u^* \delta x^3 g_3}{6} + \frac{u^* \delta x^2 g_2}{2} + \frac{\delta u \delta x^2 g_2}{2} + \delta u \delta x g_1 + o(\|\delta x, \delta u\|^3)$$

The mixed terms are essential: the terms containing $\delta u \delta x$ and $\delta u \delta x^2$ are generated by the voltage dependence of $ug(x)$, even though the conductance itself depends only on $x$. The coordinate change from Section 3.2 gives

$$\delta u = j_{12}\xi, \quad \delta x = -j_{11}\xi - \omega_0 \eta.$$

Substitution defines the transformed shared remainder. However, this substitution changes its arguments only. The inverse basis matrix must still act on the nonlinear vector to obtain the components of the new differential equations. Before simplification, this gives

$$\Phi = -\frac{\hat{\mathcal{R}}}{j_{12} C_H}, \quad \Psi = \frac{\frac{j_{11}}{C_H} - \frac{j_{12}}{\tau_k}}{j_{12}\omega_0} \hat{\mathcal{R}}$$

The zero-trace condition then implies

$$\frac{j_{11}}{C_H} - \frac{j_{12}}{\tau_k} = \frac{1}{C_H \tau_k}$$

Thus the two transformed components satisfy Eq. (8). Their proportionality is specific to this model at the critical capacitance; it was not imposed on a general planar vector field. In particular, the same proportionality holds for each second- and third-order derivative:

$$\frac{\partial^{i+j} \Psi}{\partial \xi^i \partial \eta^j} = -\frac{1}{\tau_k \omega_0} \frac{\partial^{i+j} \Phi}{\partial \xi^i \partial \eta^j}, \quad i + j \in \{2,3\}.$$

## 4.3 Explicit transformed derivatives

The next step is to differentiate the transformed polynomial. This is where the coordinate scale and the factorial factors of the Taylor expansion enter the calculation. Writing the derivatives explicitly makes their signs and their dependence on the original model transparent. The second derivatives are

$$\Phi_{\xi\xi} = \frac{j_{11}(-j_{11}u^* g_2 + 2j_{12}g_1)}{j_{12}C_H}$$

$$\Phi_{\xi\eta} = \frac{\omega_0(-j_{11}u^* g_2 + j_{12}g_1)}{j_{12}C_H}$$

$$\Phi_{\eta\eta} = -\frac{u^* {\omega_0}^2 g_2}{j_{12}C_H}$$

The third derivatives are

$$\Phi_{\xi\xi\xi} = \frac{{j_{11}}^2(j_{11}u^* g_3 - 3j_{12}g_2)}{j_{12}C_H}$$

$$\Phi_{\xi\xi\eta} = \frac{j_{11}\omega_0(j_{11}u^* g_3 - 2j_{12}g_2)}{j_{12}C_H}$$

$$\Phi_{\xi\eta\eta} = \frac{{\omega_0}^2(j_{11}u^* g_3 - j_{12}g_2)}{j_{12}C_H}$$

$$\Phi_{\eta\eta\eta} = \frac{u^* {\omega_0}^3 g_3}{j_{12}C_H}$$

The derivatives of $\Psi$ follow by the factor established in subsection 4.2. Pure cubic monomials contribute a factor of six when differentiated three times, whereas mixed cubic monomials contribute a factor of two. Keeping these factors is necessary for consistency with the planar formula. Eqs. (A.1)–(A.3) of Appendix A give the equivalent monomial-coefficient representation; the expressions above are the same derivatives written directly in terms of the conductance derivatives.

## 4.4 First Lyapunov coefficient of the memristive oscillator

All quantities required by Eq. (9) are now available. We substitute the transformed derivatives and use the critical relations to eliminate the auxiliary Jacobian entries, the squared frequency and the critical capacitance. The resulting expression is

$$\ell_1 = \frac{Ru^* g_1(u^* g_1 - 1)}{16{\tau_k}^3(Rg_0 + 1)^2(Rg_0 - u^* g_1 + 1)}\mathcal{H}$$

The conductance polynomial $H$ is given in the grouped form of Eq. (A.5). Together, these expressions coincide with Eq. (A.4). This stage completes the specialization of the planar calculation: the coefficient depends on the equilibrium voltage, the first three conductance derivatives, the series resistance and the internal response time.

The absence of an explicit capacitance does not mean that the dynamics are independent of capacitance throughout parameter space. The expression has already been restricted to the zero-trace locus. Likewise, the applied bias enters through the equilibrium and the conductance derivatives evaluated there. The result uses the normalization stated in Section 3; its sign is unchanged by the positive conversion factor associated with the specified comparison convention [11,12].

A negative coefficient gives a supercritical Hopf bifurcation and a positive coefficient gives a subcritical one, provided the local nondegeneracy conditions hold. This is a statement about the small cycle near the equilibrium. It does not, by itself, establish the presence of a remote large-amplitude attractor.

## 4.5 Interpretation in terms of the static I–V characteristic

The preceding derivation follows the model-specific calculation. We now connect it to the static characteristic, which is the additional interpretation developed in this article. At $I^* = x^*$, define the static resistance, differential resistance and two curvature resistances by

$$\rho = \frac{V(I^*)}{I^*}, \quad r_d = V'(I^*)$$

$$r_2 = I^* V''(I^*), \quad r_3 = {I^*}^2 V'''(I^*)$$

These definitions all have units of resistance. Differentiation of $g(I) = I/V(I)$ must be performed before evaluation at $I^*$. Substitution of the resulting conductance derivatives into the closed coefficient gives

$$\ell_1 = -K\Pi, \quad K = \frac{R|r_d|(-r_d+\rho)}{16{I^*}^2\rho^4{\tau_k}^3(R+r_d)(R+\rho)^2} \tag{10}$$

For compactness, write $s = R + r_d$ and $t = \rho - r_d$. The polynomial is

$$\Pi = (R + \rho)[r_2(-r_d\rho + 2st) + \rho(-{r_2}^2 + r_3 s)] - 2{r_d}^2 st \tag{11}$$

For a positive-conductance NDR operating point satisfying the Hopf conditions, $R$, $\rho$ and $\tau_k$ are positive, $r_d < 0$ and $R + r_d > 0$. Hence $K > 0$, and the sign criterion is

$$sign\, \ell_1 = -sign\, \Pi. \tag{12}$$

Thus $\Pi > 0$ corresponds to a supercritical bifurcation and $\Pi < 0$ to a subcritical bifurcation. The resistance form is an exact rearrangement of the conductance expression, not a new approximation. The derivative identities in Appendix A make the connection explicit.

## 4.6 Consequences and scope of the criterion

At a specified operating point, the sign is determined by the static characteristic and the load. The capacitance and response time determine the threshold and frequency and contribute to the coefficient magnitude, but not to this sign decision. This local statement does not imply that a bias sweep at fixed capacitance remains in the same criticality interval: varying circuit parameters can select a different operating point on the Hopf locus.

If the NDR branch is locally linear, both curvature resistances vanish. Equation (11) reduces to

$$\Pi = -2{r_d}^2 st < 0. \tag{13}$$

The Hopf bifurcation is then subcritical. The nonzero coefficient is compatible with a locally linear voltage characteristic because the conductance $I/V(I)$ is still nonlinear. A supercritical onset requires a curvature contribution of the appropriate sign and magnitude.

For a large series resistance at fixed equilibrium current, $\Pi/R^2$ tends to

$$\Gamma = 2r_2 t + r_3 \rho \tag{14}$$

Equivalently, $\Gamma = IVV''' + 2(V - IV')V''$, with derivatives taken with respect to current. Where $\Gamma$ is nonzero, its sign determines the limiting criticality. Holding the equilibrium current fixed while changing $R$ requires a corresponding change of bias through the load line. At finite load, the full polynomial should be used rather than assuming that the limiting criterion is exact.

Finally, smooth coefficient zeros must be distinguished from spline-join sign changes. On a smooth piece, a sign-changing zero can separate criticality types. At a cubic-spline join, the third derivative may have distinct one-sided limits, and the standard third-order coefficient is not assigned to that point without the necessary smoothness. Neither kind of local classification establishes the existence or basin geometry of a remote attracting cycle; such properties require separate computations in the full model.

### 4.7 Local voltage amplitude near onset

The same calculation also fixes the leading physical voltage scale of the small cycle. In the chosen normalization, the radial balance gives $r^2 \approx -\beta/\ell_1$, where $\beta = \operatorname{Re} \lambda$. Close to the capacitance threshold, $\beta \approx \sigma_C(C - C_H)$. The linear voltage projection is $\delta u \approx j_{12} r \cos\theta$, so the leading peak-to-peak excursion is

$$\Delta u = 2|j_{12}|\sqrt{-\frac{\sigma_C(C-C_H)}{\ell_1}} \tag{15}$$

Since $\sigma_C > 0$, this describes the stable small cycle for $C > C_H$ in the supercritical case and the unstable small cycle for $C < C_H$ in the subcritical case. The approximation requires the appropriate existence side and a sufficiently small distance from onset. It is not a formula for a large remote oscillation. No new fitted amplitude parameter is introduced, but the coefficient and voltage projection must be used with the same coordinate normalization.

## 5. Application to a $NbO_x$ memristor

We apply the criterion to the supplied quasi-static I–V data using the original cubic representation. After describing the fit and its critical-capacitance curve, we examine two fixed-capacitance voltage diagrams, representative phase portraits and a capacitance-continuation section. Comparisons with other fits remain supplementary diagnostics and do not replace the reference characteristic.

### 5.1 Representation of the I–V curve

The device is a $TiN/Ti/NbO_x/TiW$ memristor [13,17]. The supplied voltage–current file is the experimental input. The reference model uses $\tau_k = 12.05054\ \text{ns}$ and $R = 24\ \text{k}\Omega$. The value $C_{int} = 201\ \text{pF}$ is quoted from Ref. [13], not refitted. The smaller theoretical reference capacitances below can not be accessed with experimentally accessible total capacitances.

The 104 distinct measured currents are represented by the original cubic smoothing spline with degree 3 and smoothing parameter $s = 0.01$. The 105 input rows are stably sorted by current, retaining the first row at a repeated current. The third derivative is piecewise constant and may jump at joins, so the coefficient is evaluated locally inside smooth pieces and one-sided sign changes are distinguished from smooth zeros. Comparisons with quintic smoothing, an alternative family and a monotonicity constraint are supplementary sensitivity diagnostics; they do not replace the cubic reference used here.

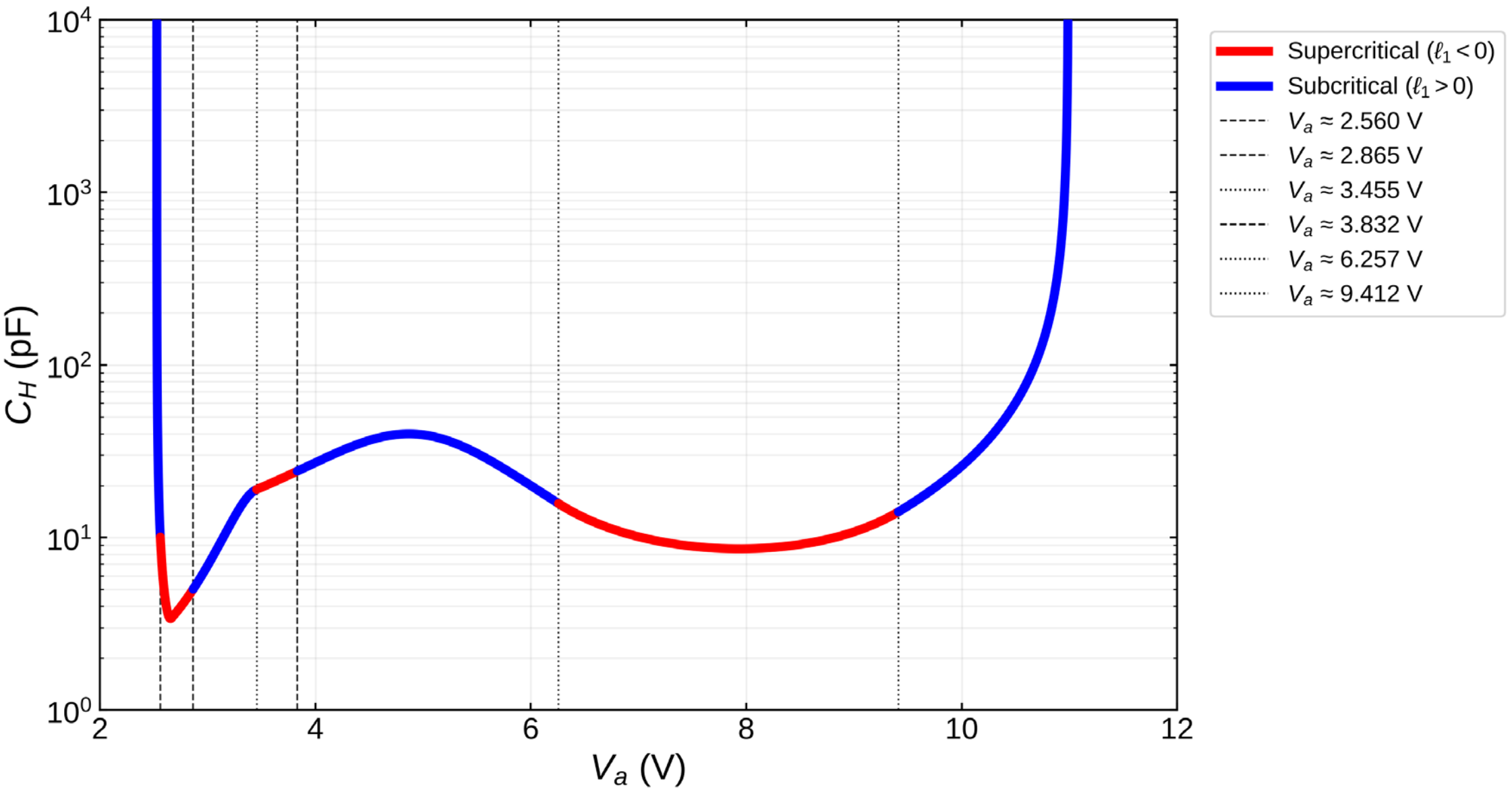

**Figure 1.** Critical-capacitance curve of the original cubic reference model at $R = 24\ \mathrm{k}\Omega$. Red: supercritical, $\ell_1 < 0$; blue: subcritical, $\ell_1 > 0$. Dashed vertical markers indicate smooth coefficient-zero crossings; dotted markers indicate sign changes at spline joins. Uniform width carries no amplitude information. The capacitance axis is logarithmic.

### 5.2 Criticality along the Hopf curve

The computed curve contains seven connected criticality intervals: four subcritical and three supercritical. Their separating voltages are approximately 2.559916, 2.864697, 3.454683, 3.831735, 6.256860 and 9.412452 V. The plotted points, colours and grouping into pieces are those of the original cubic calculation.

### 5.3 Reference cases

The reference points are $V_a = 9\ \mathrm{V}$ (supercritical; equilibrium current 0.321946915 mA, static resistance 3.954919 kΩ, differential resistance −1.303662 kΩ, $C_H = 10.766846\ \mathrm{pF}$ and frequency 6.832444 MHz) and $V_a = 5\ \mathrm{V}$ (subcritical; equilibrium current 0.146212560 mA, static resistance 10.196789 kΩ, differential resistance −0.436563 kΩ, $C_H = 39.330913\ \mathrm{pF}$ and frequency 2.268464 MHz). Figures 2 and 3 fix the corresponding critical capacitance and vary the bias. Figure 4 fixes the bias and uses the indicated relative capacitance. These are distinct sections of the same model.

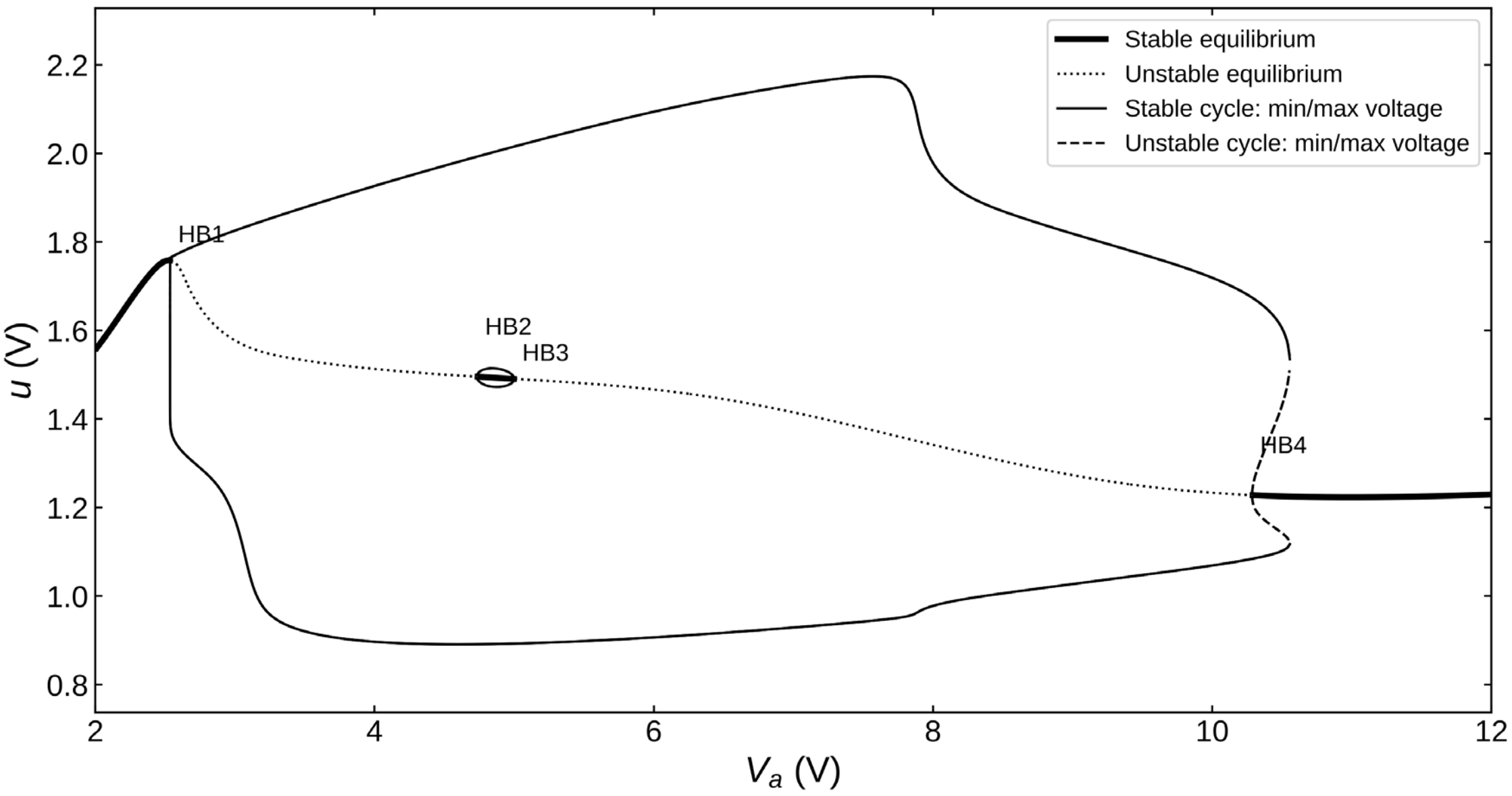

**Figure 2.** Nonzero equilibria and periodic-orbit voltage extrema at $R = 24\ \mathrm{k\Omega}$ and fixed $C = C_H(5\ \mathrm{V}) = 39.330913\ \mathrm{pF}$. Thick continuous and dotted curves denote stable and unstable equilibria; thin continuous and dashed curves denote stable and unstable cycles. Each envelope pair gives the voltage maximum and minimum of a cycle. Grey portions have no resolved stability classification.

The small inner family between HB2 (approximately 4.734 V) and HB3 (5 V) in Fig. 2 is repelling; the outer continuous envelopes represent a larger attracting oscillation. Between the two Hopf points a stable equilibrium coexists with the large stable cycle. The selected attractor can therefore depend on the initial state. The finite-excursion cycle at 5 V is not the local unstable cycle that contracts into the equilibrium. Its existence is a nonlocal property found in this model, not a universal requirement of a subcritical Hopf bifurcation.

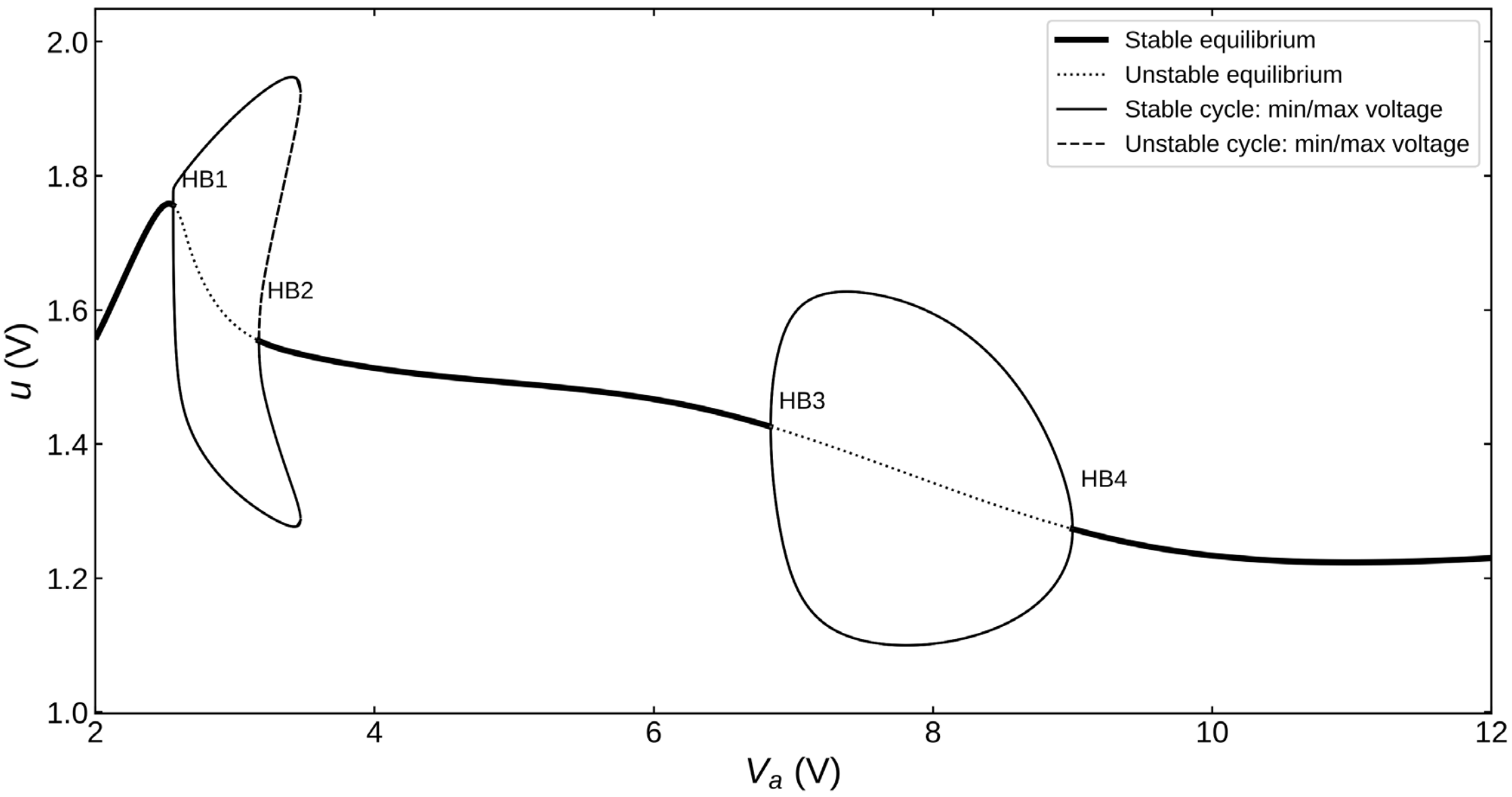

**Figure 3.** Equilibrium and periodic-orbit voltage diagram at $R = 24\ \mathrm{k\Omega}$ and fixed $C = C_H(9\ \mathrm{V}) = 10.766846\ \mathrm{pF}$. The conventions are those of Fig. 2. The envelopes depend on the applied voltage and are not phase-plane trajectories. The attracting family adjoining 9 V illustrates the local supercritical behaviour.

The attracting family between HB3 (approximately 6.838 V) and HB4 (9 V) in Fig. 3 contracts into the equilibrium as the bias increases towards 9 V, where the equilibrium recovers stability. Increasing voltage therefore terminates the oscillation locally; reversing the variation gives continuous onset. The lower-voltage family contains other attracting and repelling portions. The supercritical designation refers to the chosen reference point, and neither voltage diagram is an exhaustive catalogue of cycles.

The phase portraits in Fig. 4 illustrate the same distinction at fixed bias. At 9 V and $C = 1.03\ C_H$, illustrative trajectories approach a stable periodic orbit around the unstable equilibrium. At 5 V and $C = 0.99\ C_H$, a small repelling cycle surrounds the stable equilibrium and a larger attracting cycle also exists. The inset resolves the local repelling cycle. The full global basin geometry is not mapped by these representative portraits.

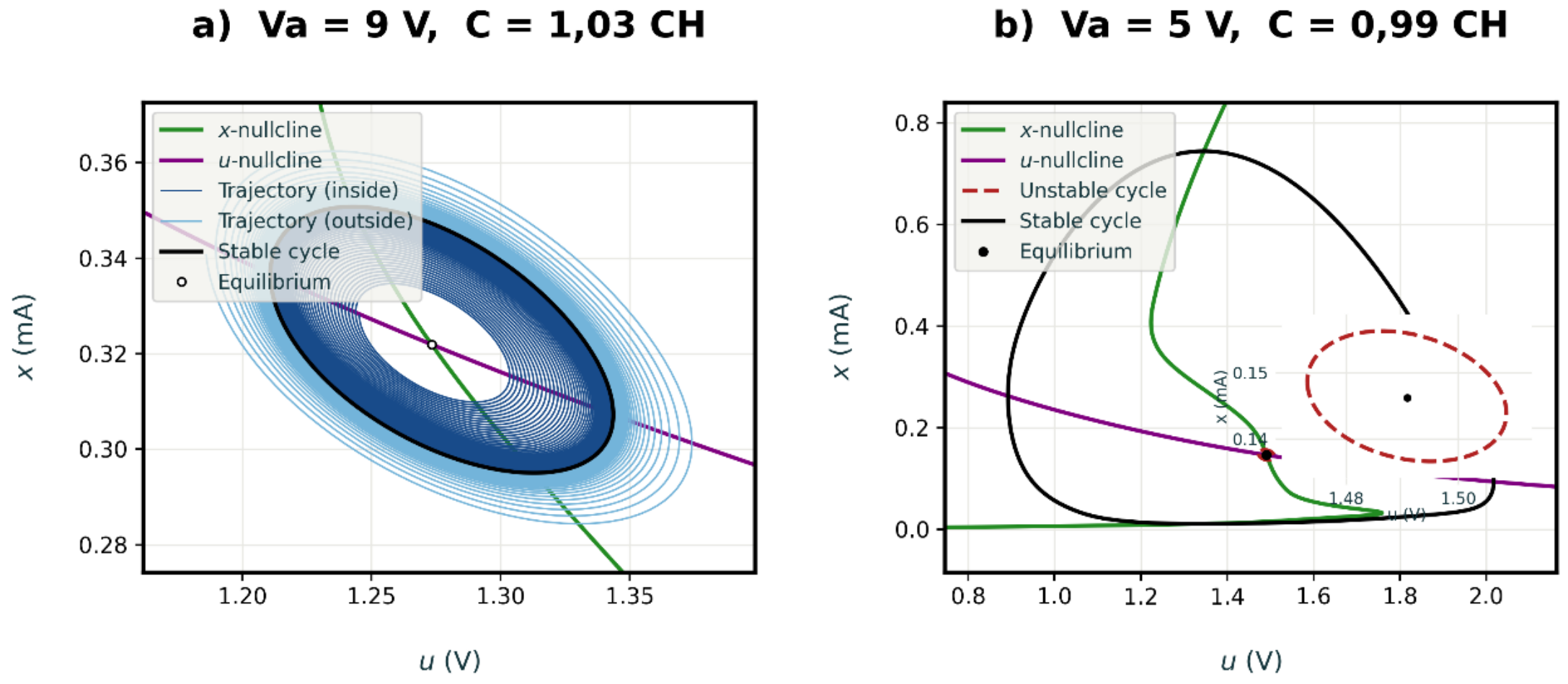

**Figure 4.** Supercritical and subcritical onset of oscillation at $R = 24\ \mathrm{k}\Omega$. (a) Phase portrait for $V_a = 9$ V and $C = 1.03\, C_H$: trajectories starting inside (dark blue) and outside (light blue) converge to the small stable cycle (black) around the unstable equilibrium (open circle). Green: $x$-nullcline, which is the I–V curve; purple: $u$-nullcline. (b) Phase portrait for $V_a = 5$ V and $C = 0.99\, C_H$: stable equilibrium (filled circle), small unstable cycle (red dashed, enlarged in the inset) and large stable cycle (black).

## 6. Discussion

The main result of this work is that, for the class of oscillators described by Eq. (1), the type of oscillation onset is encoded in the static characteristic of the device. The capacitance and the internal response time define the linear time scales and select where the Hopf bifurcation occurs, while the nonlinear organization at a given operating point depends only on how the conductance changes along the I–V curve. Equation (11) makes this explicit: four resistances, one static, one differential and two of curvature, together with the load, contain the whole information. Two general statements follow without any calculation: a straight NDR branch is always subcritical, and for large loads the criticality boundaries approach the currents where $\Gamma$ vanishes. Equation (15) supplies the leading-order voltage excursion of a small cycle in the stated normalization.

The result belongs to the dynamics of Eq. (1), in which the internal state relaxes linearly towards the instantaneous current and the same product $u\, g(x)$ enters the two balances. This structure is shared by the chemical-inductor class of models, which describe inductive and neuron-like responses of many devices with a current-like relaxing variable [14–16]. Other kinetics with the same stationary I–V curve, for instance with a cubic term in $u\, g(x) - x$ in the equation of the internal state, keep the Jacobian of Eq. (4) but add a contribution to the cubic coefficient; the same procedure extends the criterion to them.

The criterion is a practical tool for device engineering. Supercritical segments, where the amplitude is controlled continuously, are the natural operating points for oscillators in coupled networks and for analogue computing. Subcritical segments are the natural operating points for stochastic units such as p-bits wherever a large oscillation coexists with rest, as illustrated by the model sections in Figs. 2 and 4b, because the response to fluctuations is strongly enhanced near the boundary [13]. The criticality curve of Fig. 1 is constructed from a single quasi-static I–V measurement, and the target region is then reached by choosing $R$, $V_a$ and $C$ through Eq. (5). Shaping the curvature of the NDR branch, through materials or device geometry, moves the zeros of $\ell_1$.

The local criterion applies to the specified current-relaxation dynamics and to sufficiently smooth neighbourhoods of the chosen characteristic. The cubic reference curve is retained, while supplementary comparisons expose sensitivity to the derivative representation. The selected periodic solutions illustrate coexistence, but do not constitute a full classification of remote attractors, global basins or experimental hysteresis. Further independent continuation comparisons and better-resolved I–V measurements remain important for quantitative generalization.

## 7. Conclusions

We have obtained a closed expression for the first Lyapunov coefficient of the two-variable memristive oscillator with current relaxation. At a specified operating point its sign is determined by the load and four local resistances of the static characteristic, independently of the capacitance and response time. A locally linear NDR branch is subcritical, and the large-load limit is governed by a curvature combination of the I–V curve. The measured $NbO_x$ characteristic gives alternating local criticality intervals, with smooth zeros distinguished from spline-join sign changes. Reference periodic solutions illustrate the two local types and selected coexistence examples. The same normalization gives the leading-order small-cycle voltage excursion. These results provide a model-based connection between the static characteristic and oscillation onset.

## Appendix A. Transformed derivatives and equivalent closed forms

All derivatives below are evaluated at the same critical equilibrium as in Section 3. The common remainder begins at degree two. On a smooth piece its third-order expansion is

$$\widehat{\mathcal{R}} = \widehat{\mathcal{R}}_2 + \widehat{\mathcal{R}}_3 + o(\|\xi, \eta\|^3) \tag{A.1}$$

$$\widehat{\mathcal{R}}_2 = \kappa_{20}\xi^2 + \kappa_{11}\xi\eta + \kappa_{02}\eta^2$$

$$\widehat{\mathcal{R}}_3 = \kappa_{30}\xi^3 + \kappa_{21}\xi^2\eta + \kappa_{12}\xi\eta^2 + \kappa_{03}\eta^3$$

The coefficients are coefficients of monomials, not derivatives. The quadratic group is

$$\begin{gathered}
\kappa_{20} = \frac{{j_{11}}^2 u^* g_2}{2} - j_{11} j_{12} g_1 \\
\kappa_{11} = \omega_0 \left( j_{11} u^* g_2 - j_{12} g_1 \right) \\
\kappa_{02} = \frac{u^* {\omega_0}^2 g_2}{2}
\end{gathered} \tag{A.2}$$

The cubic group is

$$
\begin{gathered}
\kappa_{30} = -\frac{{j_{11}}^3 u^* g_3}{6} + \frac{{j_{11}}^2 j_{12} g_2}{2} \\
\kappa_{21} = -\frac{{j_{11}}^2 u^* \omega_0 g_3}{2} + j_{11} j_{12} \omega_0 g_2 \\
\kappa_{12} = \frac{{\omega_0}^2 \left(-j_{11} u^* g_3 + j_{12} g_2\right)}{2} \\
\kappa_{03} = -\frac{u^* {\omega_0}^3 g_3}{6}
\end{gathered}
\tag{A.3}
$$

Differentiating these monomials and using Eq. (8) gives the following second derivatives:

$$
\begin{gathered}
\Phi_{\xi\xi} = -\frac{2\kappa_{20}}{j_{12} C_H} \\
\Phi_{\xi\eta} = -\frac{\kappa_{11}}{j_{12} C_H} \\
\Phi_{\eta\eta} = -\frac{2\kappa_{02}}{j_{12} C_H}
\end{gathered}
$$

The third derivatives, including the mixed terms, are

$$
\begin{gathered}
\Phi_{\xi\xi\xi} = -\frac{6\kappa_{30}}{j_{12} C_H} \\
\Phi_{\xi\xi\eta} = -\frac{2\kappa_{21}}{j_{12} C_H} \\
\Phi_{\xi\eta\eta} = -\frac{2\kappa_{12}}{j_{12} C_H} \\
\Phi_{\eta\eta\eta} = -\frac{6\kappa_{03}}{j_{12} C_H}
\end{gathered}
$$

$$
\frac{\partial^{i+j} \Psi}{\partial \xi^i \partial \eta^j} = -\frac{1}{\tau_k \omega_0} \frac{\partial^{i+j} \Phi}{\partial \xi^i \partial \eta^j}, \quad i + j \in \{2,3\}
$$

The last line denotes repeated partial derivatives, with nonnegative integers $i$ and $j$. Substituting the derivatives into Eq. (9) and eliminating the critical linear quantities gives the conductance form

$$
\ell_1 = \frac{R\, g_1 u^* (g_1 u^* - 1)}{16\, \tau_k^3 (R g_0 + 1)^2 (R g_0 - g_1 u^* + 1)} \, \mathcal{H} \tag{A.4}
$$

To keep the expression readable without changing its terms, group the conductance polynomial by powers of $R$:

$$
\mathcal{H} = R^2 \mathcal{H}_2 + R \mathcal{H}_1 + \mathcal{H}_0 \tag{A.5}
$$

The following two abbreviations are used only to display these coefficients compactly:

$$
A_g = u^* g_1 - 1, \quad B_g = -g_1 g_3 + {g_2}^2
$$

$$
\begin{gathered}
\mathcal{H}_2 = 2 A_g g_0 {g_1}^2 + {g_0}^2 \left(u^* \left(g_0 g_3 - 4 g_1 g_2\right) + 3 g_2\right) \\
\mathcal{H}_1 = 2 u^* A_g {g_1}^3 + u^* {g_0}^2 \left(u^* B_g + 2 g_3\right) + g_0 g_2 \left(-6 u^* g_1 + 5\right) \\
\mathcal{H}_0 = u^* g_0 \left(u^* B_g + g_3\right) - 2 A_g g_2
\end{gathered}
$$

Expanding this grouped form recovers the complete polynomial without dropping or changing any term. For the connection to Section 4, differentiate $g(I) = I/V(I)$ before substituting $I = I^*$. This gives

$$g_0 = \frac{1}{\rho}$$

$$g_1 = \frac{t}{\rho^2 I^*}$$

$$g_2 = \frac{2{r_d}^2}{\rho^3 {I^*}^2} - \frac{2r_d + r_2}{\rho^2 {I^*}^2}$$

$$g_3 = -\frac{3r_2 + r_3}{\rho^2 {I^*}^3} + \frac{6r_d(r_d + r_2)}{\rho^3 {I^*}^3} - \frac{6{r_d}^3}{\rho^4 {I^*}^3}$$

With the same $s$ and $t$ as in Eq. (11), these substitutions give the exact identity

$$\mathcal{H} = -\frac{\Pi}{\rho^5 {I^*}^2}$$

Together with $u^* = \rho I^*$, this identity transforms Eq. (A.4) into Eqs. (10) and (11). It also fixes the overall minus sign in the resistance criterion.

## Declaration of competing interest

The authors declare that they have no known competing financial interests or personal relationships that could have appeared to influence the work reported in this paper.

## Declaration of generative AI and AI-assisted technologies in the manuscript preparation process

During the preparation of this work the authors used ChatGPT (OpenAI) and Claude (Anthropic) to assist with literature organization, critical reading of drafts, language editing, and the writing of simulation and plotting scripts. All models, derivations, results, and interpretations were checked by the authors, who take full responsibility for the content of the publication.

## Data availability

The data presented here can be accessed at https://doi.org/10.5281/zenodo.24774696 (Zenodo) under the license CC-BY-4.0 (Creative Commons Attribution 4.0 International).

## Acknowledgements

The authors acknowledge support from the European Research Council (ERC) via Horizon Europe Advanced Grant, grant agreement nº 101097688 (“PeroSpiker”). Funding for open access charge: CRUE-Universitat Politècnica de València.